\documentclass[reprint,amsmath,amssymb,aps,prl,superscriptaddress]{revtex4-2}

\usepackage[T1]{fontenc}
\usepackage{graphicx}
\usepackage{dcolumn}
\usepackage{bm}
\usepackage{xcolor}
\usepackage[normalem]{ulem}

\definecolor{knownorange}{RGB}{205,105,0}

\newcommand{\dd}{\mathrm d}

\newcommand{\Cl}{C_\ell}
\usepackage[colorlinks=true,linkcolor=blue,citecolor=blue,urlcolor=blue]{hyperref}
\newcommand{\hidesec}[1]{}

\begin{document}

\newcommand{\TBD}[1]{{\color{red}#1}}
\newcommand{\EI}{\textsf{EI}}
\newcommand{\LI}{\textsf{LI}}
\newcommand{\CO}{\textsf{CO}}
\newcommand{\X}[1]{\textsf{X#1}}

\title{\textbf{Primordial Black Holes from Subdominant Phase Transitions during Inflation}
}%

\author{Jose A. R. Cembranos}
\email{cembra@ucm.es}
\affiliation{Departamento de F\'{i}sica Te\'{o}rica and Instituto de F\'{i}sica de Part\'{i}culas y del Cosmos (IPARCOS-UCM), Universidad Complutense de Madrid, 28040 Madrid, Spain}
\author{Jes\'{u}s Luque}
\email{jesluque@ucm.es}
\affiliation{Departamento de F\'{i}sica Te\'{o}rica and Instituto de F\'{i}sica de Part\'{i}culas y del Cosmos (IPARCOS-UCM), Universidad Complutense de Madrid, 28040 Madrid, Spain}
\author{Javier Rubio}
\email{javier.rubio@ucm.es}
\affiliation{Departamento de F\'{i}sica Te\'{o}rica and Instituto de F\'{i}sica de Part\'{i}culas y del Cosmos (IPARCOS-UCM), Universidad Complutense de Madrid, 28040 Madrid, Spain}

\begin{abstract}
First-order phase transitions during inflation can seed primordial black holes even when their energy is subdominant: variations in conversion time alter the inflaton trajectory, generating curvature gradients enhanced by slow roll and bubble expansion. Unlike in the radiation era, black hole masses depend exponentially on nucleation time rather than on the transition energy scale. Monte Carlo realizations reveal strongly aspherical candidates and nearly spherical perturbations from isolated bubbles passing calibrated collapse thresholds. Their contribution to dark matter
could be significant.
\end{abstract}

\maketitle

\textit{Introduction}---First-order phase transitions (FOPTs) can seed primordial black holes (PBHs) through stochastic variations in the time of vacuum conversion. In radiation domination, this mechanism typically requires strong supercooling, as late-converting regions retain vacuum energy while their surroundings redshift~\cite{Liu:2021svg,Lewicki:2023ioy,Gouttenoire:2023naa,Lewicki:2024ghw,Franciolini:2025ztf}. Inflationary vacuum bubbles, by contrast, have been studied as isolated objects with nonzero interior vacuum energy that collapse or develop baby universes~\cite{Garriga:2015fdk,Deng:2017uwc,Deng:2020mds,Kusenko:2020pcg,Huang:2023chx,Huang:2023mwy,Kleban:2023ugf,BarrosoVarela:2026ewf}, or as regions where the inflaton becomes trapped~\cite{Escriva:2023uko}. For a spectator sector coupled to the inflaton, the transition also backreacts on the inflaton and sources curvature perturbations, whose power spectrum and non-Gaussianity have been computed as sources of induced gravitational waves and observable bispectra~\cite{An:2023jxf,An:2024oui,Garbrecht:2025crs,Barir:2022kzo}. These works characterize the statistics of small perturbations; whether individual configurations become nonlinear and collapse has, to our knowledge, not been addressed.

We show that vacuum decay during inflation can generate supercritical curvature perturbations without dominating the energy density or interrupting slow roll. The mechanism combines the $1/\epsilon$-enhanced sensitivity of the inflaton trajectory to the potential slope with a geometrical enhancement from bubble expansion. Rather than computing correlation functions, we follow the nonlinear conversion-time field of individual realizations through the $\delta N$ formalism and confront it with calibrated collapse thresholds, analytically for isolated bubbles and through Monte Carlo realizations. Since spectator sectors whose vacuum structure depends on the inflaton are generic, this opens a channel for PBH dark matter and induced gravitational waves that do not require a dominant or strongly supercooled transition.

\textit{Inflationary response}---We consider a spectator sector that undergoes a FOPT while the inflaton $\phi$ slowly rolls down its potential $ V(\phi)$. Before the transition, the spectator field sits in a false vacuum whose energy density lies $\Delta V(\phi)$ above the true one, where the dependence on $\phi$ arises from the coupling between both sectors. Its fraction of the total energy density, $f_{\rm PT}\equiv\Delta V/(3H^2M_{\rm Pl}^2)\ll 1$ (with $M_{\rm Pl}$ the reduced Planck mass) is small enough to neglect its backreaction on the background Hubble rate. A negligible contribution to the energy density need not imply a negligible contribution to the
inflaton force. In slow roll, one has
\begin{equation}
3H\dot\phi\simeq-\begin{cases}V_{,\phi}+\Delta V_{,\phi},&\text{false vacuum},\\V_{,\phi},&\text{true vacuum}.
\end{cases}\label{slowrollforce}
\end{equation}
The slow-roll suppression of $V_{,\phi}$ makes the integrated expansion sensitive to even small vacuum-energy contributions. Bubbles of the true vacuum nucleate with a rate per unit physical volume $\Gamma(N)$, with $N$ the number of $e$-folds, and their walls expand at the speed of light. A point $\mathbf{x}$ remains in the false vacuum until it is reached by the first bubble wall at the conversion time, $N_c(\mathbf{x})$. Its conformal conversion time is given by
\begin{equation}
\sigma_c(\mathbf{x}) = \max_j\big(\sigma_j - |\mathbf{x}-\mathbf{x}_j|\big),
\label{eq:coverage}
\end{equation}
where $\sigma\equiv\tau_{\rm end}-\tau$ is the conformal time left until the end of inflation and $(\mathbf{x}_j,\sigma_j)$ is the nucleation event of the $j$th bubble. For points not reached before the end of inflation, we set $\sigma_c=0$ according to the completion prescription below.

Nucleations follow a Poisson process (see End Matter). For incomplete transitions, we impose conversion of the remaining false vacuum at the end of inflation on a uniform-density hypersurface; this is a completion prescription, not a dynamical prediction.

On scales larger than the Hubble radius, each region evolves as an independent Friedmann--Lema\^itre--Robertson--Walker universe~\cite{Starobinsky:1985ibc,Sasaki:1995aw,Wands:2000dp,Lyth:2004gb}, in which the inflaton rolls in $V+\Delta V$ until $N_c$ and in $V$ afterwards. Different conversion times lead to different expansion histories. Within the separate universe formalism, the curvature perturbation on uniform-density hypersurfaces is given by the $\delta N$ formula
\begin{equation}
\zeta(\mathbf{x}) = K\big(N_c(\mathbf{x})\big) - \langle K\rangle ,
\label{eq:deltaN}
\end{equation}
where $K(N_c)$ denotes the integrated expansion of a region converting at $N_c$ from a common initial hypersurface to a fixed final-density hypersurface, up to an irrelevant additive constant. We compute $K$ numerically by integrating the background equations through inflation and reheating until all regions have converted and the evolution is adiabatic, so that $\zeta$ is conserved on superhorizon scales. To develop some intuition, we expand the inflationary response to first order in $\Delta V$ and at leading order in slow roll,
\begin{equation}
\frac{dK}{dN_c} \simeq f_{\rm PT}\left(1+\frac{\tilde\alpha}{2\epsilon}\right), \qquad \tilde\alpha\equiv\frac{d\ln\Delta V}{dN},
\label{eq:Ksr}
\end{equation}
with $\epsilon$ the first slow-roll parameter and all quantities evaluated at $N_c$. The first term reflects the extra vacuum energy; the second, the change in the inflaton force, enhanced by the inverse slow-roll parameter. Along the unperturbed slow-roll trajectory, $d\phi/dN\simeq-M_{\rm Pl}^2V_{,\phi}/V$, one has
\begin{equation}
\frac{\Delta V_{,\phi}}{V_{,\phi}}\simeq-\frac{\tilde\alpha f_{\rm PT}}{2\epsilon}.
\end{equation}
The relevant hierarchy is $f_{\rm PT}\ll1$, while $|\tilde\alpha|f_{\rm PT}/(2\epsilon)$ need not be small. We restrict ourselves to monotonic effective potentials, avoiding inflaton trapping~\cite{Escriva:2023uko}, $\tilde\alpha f_{\rm PT}/(2\epsilon)<1$. The sign of $\dd K/\dd N_c$ connects the inflaton dynamics to the geometry of the perturbation. For a positive response, late-converting false-vacuum pockets bounded by several bubbles acquire a positive curvature contrast. For sufficiently negative $\tilde\alpha$ ($\tilde\alpha<-2\epsilon$ in Eq.~\eqref{eq:Ksr}), early-converting regions instead accumulate more expansion, potentially inheriting the spherical symmetry of an individual
bubble. We use the full numerical response throughout.

The energy released by the transition redshifts away within a few $e$-folds and barely affects $\zeta$ (End Matter), unlike supercooled transitions during radiation domination~\cite{Gouttenoire:2026vgf}. For light-speed walls, $|\nabla N_c|=a(N_c)H(N_c)$, introducing the comoving Hubble scale $r_H(N_c)\equiv[a(N_c)H(N_c)]^{-1}$. To suppress structure below the validity scale of the separate-universe approximation, including kinks at bubble collisions, we smooth $\zeta$ with a Gaussian of fixed width $\lambda=\kappa r_H[N_c(r_m^{(0)})]$, where $r_m^{(0)}$ is the unsmoothed compaction peak, and vary $\kappa\in[0.5,2]$~\cite{Young:2019osy}. Our overdensities typically extend over $10$--$30$ Hubble radii at generation and remain superhorizon until radiation-era re-entry, although the validity of $\delta N$ across their narrower curvature layers must be assessed separately. For definiteness, we adopt the Starobinsky potential~\cite{Starobinsky:1980te,Cembranos:2026cat} as the inflationary background and parametrize
\begin{equation}
\begin{aligned}
\Delta V &= 3f_{{\rm PT},*}H_*^2M_{\rm Pl}^2\, e^{\alpha y-\alpha_2 y^2/2},\\
\Gamma &= \lambda_{\rm PT}H_*^4\, e^{\beta y-\gamma^2 y^2/2}.
\end{aligned}
\label{eq:model}
\end{equation}
Here $y\equiv N-N_*$, with $N_*$ the onset of nucleation, $H_*\equiv H(N_*)$, and $f_{{\rm PT},*}$ the initial energy fraction. Thus, $\tilde\alpha=\alpha-\alpha_2y$. Rather than specifying a microscopic model for $\Gamma=\Gamma_0e^{-S_E}$, we adopt $\Gamma\propto\Delta V^c$, giving $\beta=c\alpha$ and $\gamma^2=c\alpha_2$. Neglecting variations of the prefactor, the local logarithmic slope is $c=\tilde c S_E$, with $\tilde c\equiv-d\ln S_E/d\ln\Delta V$ ranging from unity for uniform potential rescaling to three in the thin-wall
limit at fixed tension~\cite{Coleman:1977py}.
We adopt $c=30$ and test $c=10$--$80$.
The normalization $\lambda_{\rm PT}$ and the initial energy fraction $f_{{\rm PT},*}$ are independent parameters.

We evaluate Eqs.~\eqref{eq:coverage} and~\eqref{eq:deltaN} on concentric shells around random centres in Monte Carlo realizations. Wall energy has little effect on nearly spherical events (End Matter). We consider three benchmarks specified by $(\Delta N_{\rm PT},\alpha,\alpha_2,\lambda_{\rm PT},f_{{\rm PT},*})$, where $\Delta N_{\rm PT}$ is the interval between nucleation onset and the end of inflation. The early-incomplete (\EI) and late-incomplete (\LI) transitions, $(30,0.2,0.1,3\times10^{-4},2\times10^{-3})$ and $(10,0.6,0.3,3\times10^{-9},1.3\times10^{-2})$, leave a residual false-vacuum fraction at the end of inflation, $\bar F(N_{\rm end})\simeq0.5$. The completing (\CO) benchmark,
$(30,0.04,0.002,1.5\times10^{-6},2.2\times10^{-2})$, completes five $e$-folds before the end of inflation. These benchmarks illustrate the mechanism rather than its observational viability.

\textit{From vacuum bubbles to nonlinear curvature perturbations}---To assess whether an overdensity collapses, we use the compaction function $C$~\cite{Shibata:1999zs,Musco:2020jjb,Harada:2015yda}. On superhorizon scales, $C$ is time independent and set by the curvature profile around the centre of the overdensity. We evaluate it in the comoving slicing, in which the collapse thresholds are defined, and for re-entry during radiation domination. Since our perturbations are not necessarily spherically symmetric, we follow the standard prescription~\cite{Germani:2019zez,Mizuguchi:2024kbl} and evaluate it on the angular average of the smoothed $\zeta$, $\bar\zeta(r)\equiv\langle\zeta\rangle_\Omega$:
\begin{equation}
  C(r) = \frac{2}{3}\Big[1 - \big(1 - \langle D\rangle_\Omega\big)^2\Big],
  \quad
  \langle D\rangle_\Omega \equiv -r\,\bar\zeta'(r),
  \label{eq:CompactionFunction}
\end{equation}
where $r$ is the comoving radial coordinate and a prime denotes $d/dr$. By construction, the compaction function is bounded above by $2/3$.

The areal radius $R=a\tilde r$, with $\tilde r=re^{\bar\zeta}$, grows monotonically with $r$ as long as $\langle D\rangle_\Omega<1$ (type I); where $\langle D\rangle_\Omega>1$ it decreases, and the perturbation is of type II~\cite{Kopp:2010sh,Carr:2014pga,Uehara:2024yyp}. For type I, collapse requires the maximum of $C$, at $r_m$, to exceed a threshold $\delta_c(q)$ that depends on the shape of the profile through the curvature $q$ of $C$ there~\cite{Escriva:2019phb,Musco:2020jjb}. For type II, collapse is formulated in terms of the unbounded linear compaction $C_\ell=4\langle D\rangle_\Omega/3$: its maximum $C_{\ell,m}$, at $r_\ell$, must exceed a threshold set by its curvature $\kappa_E=-r_\ell^2C_\ell''(r_\ell)$~\cite{Escriva:2025rja}. Explicit expressions are given in the End Matter. Since these thresholds were calibrated on spherical profiles, threshold crossings identify candidates, not confirmed collapse, for nonspherical ones~\cite{Yoo:2020lmg, Escriva:2024lmm}. In the incomplete transitions, however, we numerically find nearly spherical type-II perturbations that pass this test, for which the geometric assumptions underlying the spherical
thresholds are well justified (see below). Each of them is produced by an isolated bubble, which allows an analytical description.

\begin{figure}[!tb]
  \centering
  \includegraphics[width=0.96\columnwidth]{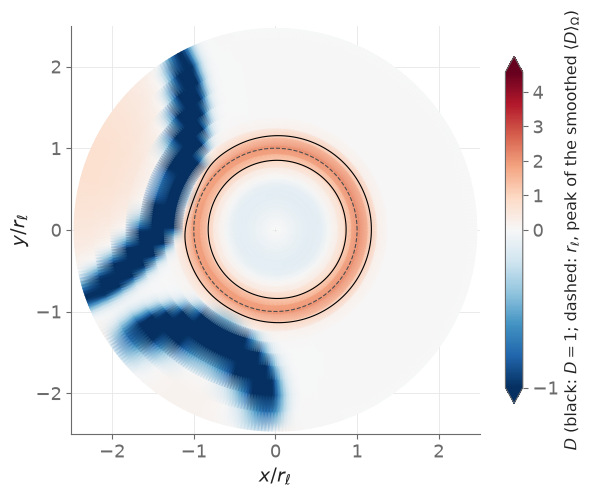}\par
  \includegraphics[width=0.96\columnwidth]{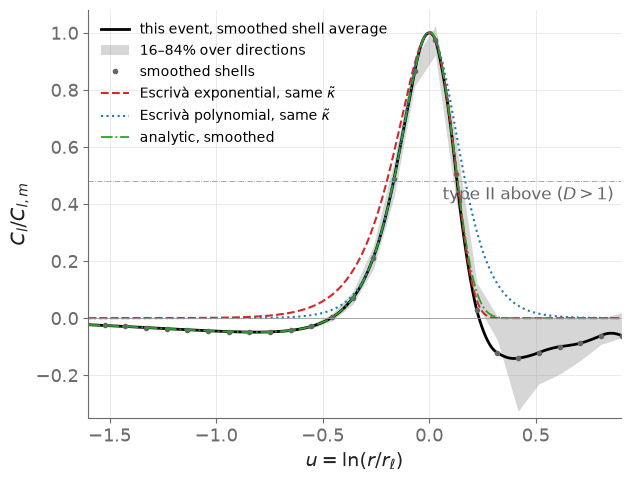}
  \caption{Nearly spherical type-II event from \textsf{LI}, about the maximum of $\zeta$, 
 with $\zeta$ smoothed using a fixed width $\lambda=0.10\,r_\ell$ ($\kappa=1$). (a) Slope $D$ in the plane through the centre. Solid black lines mark $D=1$ and enclose the type-II region, the dashed line marks the peak $r_\ell$ of $\langle D\rangle_\Omega$, and the dark blue bands are the walls of neighbouring bubbles. (b) Normalized linear compaction of the shell-averaged profile (solid), with its 16--84\% range over directions (grey band), compared with the isolated-bubble profile of Eq.~(\ref{doubleamp}), computed with the numerical response and smoothed in the same way (green dash-dotted), and with the exponential (dashed) and polynomial (dotted) profiles of Ref.~\cite{Escriva:2025rja} with the same $\tilde\kappa_E=\kappa_E/C_{\ell,m}=58$. The grey dash-dotted line marks the type-II boundary, $\langle D\rangle_\Omega=1$. For this event, $\sigma_D/\langle D\rangle_\Omega=0.03$ on the smoothed peak shell and $0.05$ before smoothing, $C_{\ell,m}=2.77$ and $\kappa_E=161$.}
  \label{fig:sphere}
\end{figure}

Consider a bubble nucleated at $N_n$. For nearly constant $H$, it has an asymptotic comoving radius $r_n=(a_nH_n)^{-1}$ and reaches the radius $r=r_n(1-e^{-s})$ at $N=N_n+s$. Writing $A(N)\equiv-\dd K/\dd N$, positive where the response is negative, Eq.~\eqref{eq:deltaN} gives, within the region reached first by this bubble and about its nucleation point,
\begin{equation}
N_c(r)=N_n-\ln\!\left(1-\frac{r}{r_n}\right),\quad D=A(N_c)\,\frac{r}{r_n-r}.
\label{isolated}
\end{equation}
By spherical symmetry, the radial slope $D\equiv-r\,\partial_r\zeta$ is isotropic and $\langle D\rangle_\Omega=D$. Since $r_n-r=r_H(N_c)$ in this approximation, the slope is the local inflationary response multiplied by the bubble radius in Hubble units,
\begin{equation}
\Cl=\frac43\,A(N_c)\,\frac{r}{r_H(N_c)}=\frac43\,A(N_n+s)\,(e^{s}-1).
\label{doubleamp}
\end{equation}
The shell of positive linear compaction forms where $A>0$, even if the bubble nucleated earlier. Slow roll amplifies the inflationary response, while bubble expansion concentrates its radial variation into a thin shell near $r_n$. In the force-dominated regime of Eq.~\eqref{eq:Ksr}, with $\tilde{\alpha}<0$, their combined effect is quantified by
\begin{equation}
\Xi\equiv A\frac{r}{r_H}\simeq
\frac{|\tilde{\alpha}|f_{\rm PT}}{2\epsilon}
\frac{r}{r_H}.
\label{eq:Xi}
\end{equation}
Since $D=\Xi$ for an isolated bubble, type-II geometries arise where $\Xi>1$, even when both the released energy fraction and the local inflationary response
are small.

The maximum of $\Cl$ results from the competition between the growth of the bubble in Hubble units and the decay of the response,
\begin{equation}
\left.\frac{\dd\ln A}{\dd N}\right|_{N_\ell}=-\frac{1}{1-e^{-s_\ell}},\qquad s_\ell=N_\ell-N_n.
\label{peak}
\end{equation}
For $s_\ell\gg1$, it occurs where $\dd\ln A/\dd N\simeq-1$, independently of $N_n$, and $r_\ell\simeq r_n$. The collapse test of Eq.~\eqref{eq:Escriva} needs the curvature of the peak, which in this approximation reads
\begin{equation}
\frac{\kappa_E}{C_{\ell,m}}=e^{s_\ell}-(e^{s_\ell}-1)^2\left.\frac{\dd^2\ln A}{\dd N^2}\right|_{N_\ell}.
\label{shape}
\end{equation}
These expressions estimate the unsmoothed profile of an isolated bubble. For the nearly spherical candidates, none of which is truncated by other bubbles or by the end of inflation, they reproduce $C_{\ell,m}$ to within $5\%$ and $\kappa_E/C_{\ell,m}$ to within $20\%$. The collapse test, however, is applied after smoothing over $\kappa\,r_H(N_c)$.

\begin{figure}[!tb]
  \centering
  \includegraphics[width=\columnwidth]{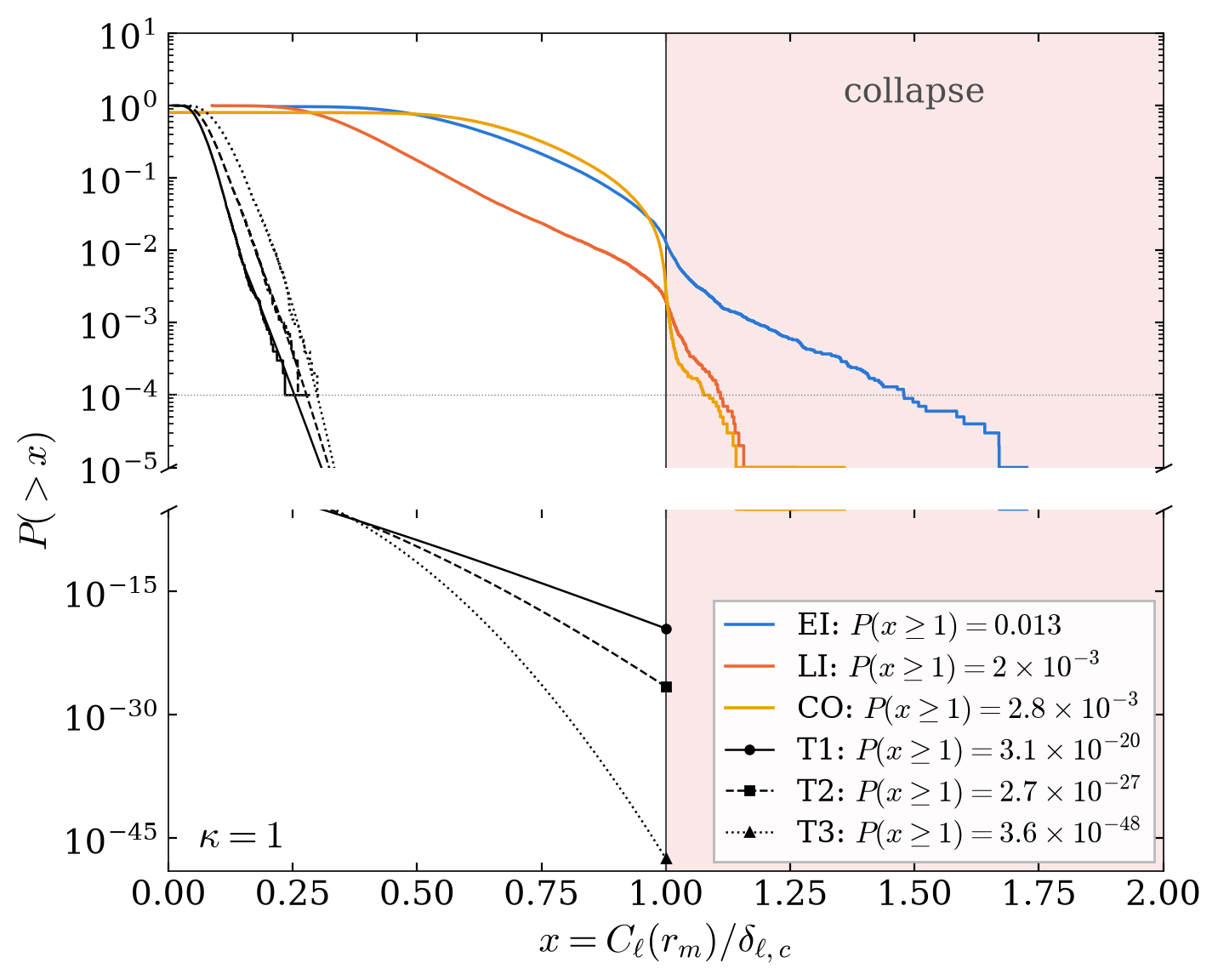}
  \caption{Tail of the probability that the compaction at its maximum $r_m$ exceeds the collapse threshold, $P(>x)$, with $x=C_\ell(r_m)/\delta_{\ell,c}$, for profiles radially smoothed over $\kappa\,r_H(N_c(r_m^{(0)}))$ with $\kappa=1$. Shaded: $x\ge1$, satisfying the initial collapse criterion. Coloured lines: the benchmarks \EI, \textsf{LI} and \textsf{CO}, $10^5$ realizations each. Black lines: \textsf{T1}--\textsf{T3}, with $(\Delta N_{\rm PT},\alpha,\alpha_2,\lambda_{\rm PT},f_{{\rm PT},*})=(30,0.2,0.00167,1.4\times10^{-15},2.6\times10^{-3})$, $(30,0.1,0.00333,1.1\times10^{-20},1.2\times10^{-2})$ with $c=80$, and $(30,0.2,0.004,5.3\times10^{-26},2.3\times10^{-3})$, $10^4$ realizations each; the top $1\%$ of each tail is fitted and extrapolated to $x=1$ (markers), shown in the compressed lower panel. The dotted line marks the $10^{-4}$ resolution of \textsf{T1}--\textsf{T3}.}
  \label{fig:probs2scales}
\end{figure}

\begin{figure}[!tb]
  \centering
  \includegraphics[width=\columnwidth]{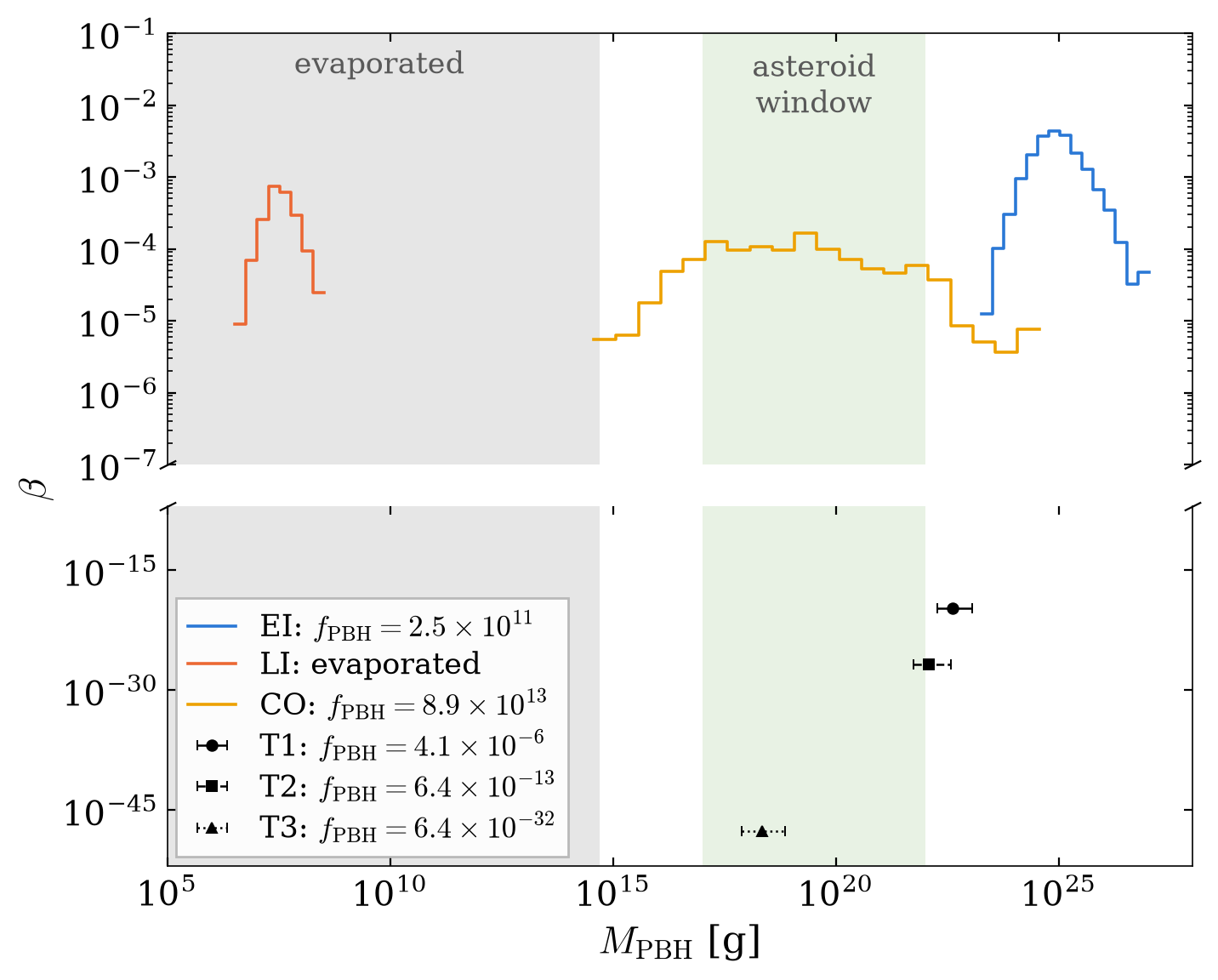}
  \caption{Initial PBH mass fraction $\beta$ per $\ln M$ for the transitions of Fig.~\ref{fig:probs2scales} ($\kappa=1$, reheating lasting $\Delta N_{\rm reh}=2$ $e$-folds). Coloured lines: \textsf{EI}, \textsf{LI} and \textsf{CO}, measured from $10^5$ realizations. Black markers: \textsf{T1}--\textsf{T3}, with total $\beta=0.6\,P(x\ge1)$ from the extrapolated fits of Fig.~\ref{fig:probs2scales}, placed at the median $M=0.6\,M_H$ of the top $1\%$ of realizations (horizontal bars: 16--84\% range). The legend gives the total $f_{\rm PBH}$. Grey band: PBHs evaporated by today ($M<5\times10^{14}$\,g). Green band: asteroid-mass window ($10^{17}$--$10^{22}$\,g).}
  \label{fig:beta2scales}
\end{figure}

\textit{Primordial black hole formation}---Applying spherical collapse thresholds to angularly averaged profiles is standard practice for PBHs from FOPTs
~\cite{Lewicki:2024ghw,Franciolini:2025ztf,Gouttenoire:2026vgf}. However, angular averaging can hide the asphericity induced by independently nucleated bubbles. To quantify this effect, we analyse the three-dimensional smoothed field $\zeta(\mathbf{x})$ of the candidates selected by the initial collapse test (End Matter). We re-centre each configuration at either the point of vanishing dipole on the peak shell or the maximum of $\zeta$, which coincide for spherical, centrally peaked profiles.

Most candidates remain strongly aspherical after re-centring, since their overdensity is shaped by several bubble walls. In the incomplete transitions, however, we find 24 and 21 nearly spherical type-II events in $10^5$ realizations of the \textsf{EI} and \textsf{LI} scenarios, respectively, satisfying Eq.~\eqref{eq:Escriva} for all three smoothing scales (End Matter). Each originates from an isolated bubble nucleated shortly after the maximum of $\Delta V$. Where $dK/dN_c<0$, the earlier-converting inner part of the bubble accumulates more expansion than its outer part, producing the spherical type-II shell described by Eq.~\eqref{isolated}. Figure~\ref{fig:sphere} shows one of these events, whose threshold lies within the calibrated range of Eq.~\eqref{eq:Escriva}, $\kappa_E\lesssim300$, for all considered smoothing scales. Its slope varies over the peak shell by only $\sigma_D/\langle D\rangle_\Omega=0.03$, and by $0.05$ without smoothing, so that its sphericity is not an artefact of the smoothing. Around its peak, the profile follows the families on which Eq.~\eqref{eq:Escriva} was calibrated, with a weakly compensated tail (Fig.~\ref{fig:sphere}(b)). These events are not an artefact of the rate: for $\Gamma\propto\Delta V^{c}$ with $c=10$ and $80$ we find a similar number of events (End Matter).

The existence of nearly spherical supercritical configurations provides evidence for PBH formation independently of the fate of the aspherical candidates. Their abundance in the regime $f_{\rm PBH}\lesssim1$ cannot be measured directly from our current sample, since even a single collapse in the relevant mass range yields an excessive abundance, but it can be estimated directly for isolated bubbles (see below).

\textit{Mass spectrum and abundance}---Under the spherical-collapse approximation, a realization that satisfies the collapse criterion forms a PBH when its overdensity re-enters the horizon during radiation domination. We estimate the mass of each supercritical configuration using the critical scaling prescription of Refs.~\cite{Niemeyer:1997mt,Musco:2008hv,Musco:2012au}
(End Matter). For an isolated bubble, the relevant scale is the comoving areal radius of its peak, $\tilde r_\ell=r_\ell e^{\bar\zeta(r_\ell)}$, which re-enters when $aH\tilde r_\ell=1$. For a reheating stage of $\Delta N_{\rm reh}$ $e$-folds with constant equation of state $w_{\rm reh}$, followed by radiation domination, one has
\begin{equation}
\begin{split}
M\simeq{}&\eta\,\frac{4\pi M_{\rm Pl}^2}{H_{\rm end}}\,e^{2(N_{\rm end}-N_n)}\,e^{(1-3w_{\rm reh})\Delta N_{\rm reh}/2}\,F_\ell^2,\\
F_\ell={}&\frac{H_{\rm end}}{H_n}\left(1-e^{-s_\ell}\right)e^{\bar\zeta(r_\ell)},
\end{split}
\label{eq:Miso1}
\end{equation}
with $\eta=M/M_H$. The exponential dependence on the nucleation time dominates the mass hierarchy whenever variations in $\eta F_\ell^2$ are sufficiently small. Nucleating 20 $e$-folds earlier then increases the characteristic mass by $40/\ln 10\simeq17$
orders of magnitude. For the nearly spherical candidates, Eq.~\eqref{eq:Miso1} with $\eta=1$ reproduces the numerically determined horizon
mass at re-entry of $\tilde r_\ell$ to within 0.06 decades. From the masses of all collapsing realizations, we obtain the fraction of the energy density that collapses into PBHs per logarithmic mass interval, $\beta(M)$, and their fraction of the dark matter today, $f_{\rm PBH}$~\cite{Carr:2020gox,Gouttenoire:2026vgf} (End Matter).

Figure~\ref{fig:probs2scales} shows the fraction of realizations whose collapse ratio exceeds $x\equiv C_\ell(r_m)/\delta_{\ell,c}$, where $\delta_{\ell,c}$ follows from inverting $C=C_\ell-\frac38C_\ell^2$ at $C=\delta_c(q)$~\cite{Gouttenoire:2026vgf}. For type-I profiles, this map is monotonic, so $x>1$ is equivalent to the criterion of Eq.~\eqref{eq:EGS}; unlike $C$, however, $C_\ell$ does not saturate, which yields a smoother tail. In \EI, \LI\ and \CO, a fraction of order $10^{-3}$--$10^{-2}$ of the realizations satisfies the adopted collapse criterion,
nearly independently of the smoothing scale. Under the spherical collapse approximation, the resulting PBHs (Fig.~\ref{fig:beta2scales}) exceed the dark matter abundance by 11--14 orders of magnitude, except for \LI, whose PBHs have evaporated~\cite{Carr:2026hot,Montero-Camacho:2019jte}. The abundances required for PBHs to constitute the dark matter are far below our Monte Carlo resolution. These benchmarks thus illustrate the efficiency of the mechanism rather than its observational viability.

By contrast, in the \textsf{T1}--\textsf{T3} completing transitions, no realization reaches $x=1$, and we extrapolate the tails as in Ref.~\cite{Gouttenoire:2026vgf}, fitting $P(>x)=P_0\,e^{-(x/x_0)^p}$ to the top $1\%$ of realizations. Their overdensities span only $\sim4$--$5$ Hubble radii, so the result depends strongly on the smoothing scale and on the fit: for $\kappa=1$, $f_{\rm PBH}\lesssim10^{-5}$, while \textsf{T2} reaches $f_{\rm PBH}\simeq0.8$ for $\kappa=2$, and varying the fitted fraction of the tail shifts $f_{\rm PBH}$ by 6--10 decades. An independent abundance estimate follows from the isolated-bubble picture. At fixed inflationary response, reducing $\lambda_{\rm PT}$ makes bubbles rarer without weakening the perturbation generated by an isolated bubble, while the probability of a collision decreases with it. In the dilute regime (End Matter), the abundance of isolated supercritical bubbles is linear in $\lambda_{\rm PT}$, while configurations requiring several independent nucleations are suppressed by higher powers. For each nucleation time, the isolated-bubble profile obtained from the numerical response determines collapse and mass, yielding a semi-analytical abundance without Monte Carlo sampling or tail extrapolation. This agrees with single-bubble Monte Carlo realizations to within $1\%$
(End Matter). For the inflationary response of \textsf{EI} shifted to $\Delta N_{\rm PT}=22.5$, it yields $f_{\rm PBH}=1$, with masses peaked at $M\simeq8\times10^{18}\,$g inside the asteroid-mass window~\cite{Montero-Camacho:2019jte,Carr:2026hot}, for $\lambda_{\rm PT}\simeq9\times10^{-21}$, within one decade from the smoothing scale, the characteristic radius and the mass prescription. Since $\Delta V$ has decayed by the end of inflation, the completion prescription does not affect this result, and since the bubbles are isolated, spherical thresholds are justified.

\textit{Conclusions}---
Vacuum decay during inflation can generate supercritical curvature perturbations without dominating the energy density. For an isolated bubble, the slow-roll-enhanced inflaton response multiplied by the bubble radius in Hubble units, $\Xi$, controls the emergence of type-II geometries.

Our Monte Carlo simulations show that most candidates remain strongly aspherical after re-centring, whereas isolated bubbles generate nearly spherical type-II perturbations satisfying the collapse criterion across
all tested smoothing scales. Their agreement with our analytical description provides evidence for PBH formation
independently of the fate of aspherical candidates. Unlike in radiation domination, the characteristic PBH mass
depends exponentially on the nucleation epoch rather than on the transition energy scale.

In the dilute regime, the abundance of isolated supercritical bubbles scales linearly with the nucleation rate and follows semi-analytically from the profile of a single bubble. This calculation, validated against Monte Carlo realizations, gives $f_{\rm PBH}=1$ in the asteroid-mass window for $\lambda_{\rm PT}\simeq10^{-20}$, within one decade, without extrapolating rare-event tails. Although gradients across the curvature shell require a dynamical treatment, our results suggest that even
subdominant transitions during inflation can efficiently produce PBHs and potentially account for all dark matter.

\begin{acknowledgments}
\textit{Acknowledgments}---J. L. acknowledges support from the Comunidad de Madrid under predoctoral contract PIPF2024/TEC-34628. J. R. is supported by a Ram\'on y Cajal contract of the Spanish Ministry of Science and Innovation with Ref. RYC2020-028870-I. This work is also part of the COST (European Cooperation in Science and Technology) Actions CA21106, CA21136, CA22113 and CA23130. This research was further supported by the project PID2022-139841NB-I00 and project PID2025-169600NB-C21 of MICIU/AEI/10.13039/501100011033 and FEDER, UE, and the 2025 Leonardo Grant for Scientific Research and Cultural Creation from the BBVA Foundation. The BBVA Foundation is not responsible for the opinions, comments, and content included in the project and/or its resulting outcomes, which are the sole and exclusive responsibility of the authors.
\end{acknowledgments}

\bibliography{bibliography}

\onecolumngrid
\clearpage
\twocolumngrid
\begingroup
\section*{End Matter}
\setcounter{equation}{0}
\renewcommand{\theequation}{A\arabic{equation}}
\renewcommand{\theHequation}{A\arabic{equation}}

\textit{Inflationary response and robustness}---We obtain $K$ by integrating the background equations of each
region, with $V+\Delta V$ until $N_c$ and $V$ afterwards, through the end of inflation and reheating. Equation~\eqref{eq:Ksr} follows from expanding the slow-roll $e$-fold integral to first order in $\Delta V/V$ and
\begin{equation}
\chi\equiv
\frac{\Delta V_{,\phi}}{V_{,\phi}}
\simeq
-\frac{\tilde\alpha f_{\rm PT}}{2\epsilon},
\end{equation}
and therefore requires both ratios to be small. Beyond first order, the false-vacuum trajectory is displaced relative to the unperturbed one and samples the response at a different field value. Near the peak of the response, this changes $A$
by factors between $0.5$ and $4$ for ${\max}(-\chi)\simeq0.35$--$0.84$, which is why we use the numerical response throughout.

The energy released by the conversion is treated as radiation. Treating it as matter, or neglecting it, changes $K$ by less than $4\times10^{-3}$. In a test with $2000$ realizations of \textsf{EI} and \textsf{CO}, this alters the collapse decision of fewer than $2\%$ of the collapsing realizations, mostly marginal ones whose amplitude lies within $0.1\%$ of the critical one. The bubble walls carry a fraction of this energy, which approaches unity for subhorizon bubbles and falls as $(HR)^{-1}$ for large ones. For the nearly spherical candidates, we either removed the wall energy from $\zeta$ or deposited it as radiation where the wall stops; both choices change the critical amplitude by at most $0.2\%$ and no collapse decision. For multi-bubble candidates, the fate of the wall energy in collisions is not modeled: its total amount is part of the released energy, whose effect on $K$ is small, but its spatial redistribution is not accounted for.

Reheating changes neither the collapse fractions nor, appreciably, $K$ ($|\Delta K|\lesssim4\times10^{-5}$), since $\Delta V$ has decayed by the end of inflation. It only shifts the horizon mass at re-entry, $M\propto e^{(1-3w_{\rm reh})\Delta N_{\rm reh}/2}$ [Eq.~\eqref{eq:Miso1}], so that, at fixed $\beta$, $f_{\rm PBH}\propto e^{-(1-3w_{\rm reh})\Delta N_{\rm reh}/4}$. For $\Delta N_{\rm reh}=2$--$16$, the numerical masses and $f_{\rm PBH}$ follow the matter-like slopes, $0.22$ and $-0.11$ decades per $e$-fold, except for \textsf{LI} at $\Delta N_{\rm reh}\gtrsim10$, whose overdensities re-enter during reheating.

\textit{Isolated bubbles}---For the nearly spherical candidates, the isolated-bubble profile computed with the exact conformal geometry and the numerical response reproduces the unsmoothed $\langle D\rangle_\Omega$ to better than $1\%$. With constant $H$, Eqs.~\eqref{doubleamp}--\eqref{shape} overestimate $C_{\ell,m}$ by $1\%$ (\textsf{EI}) and $5\%$ (\textsf{LI}), and $\kappa_E/C_{\ell,m}$ by $5\%$ and $20\%$; no profile is truncated by other bubbles or by the end of inflation. In \textsf{LI}, the unsmoothed peak occurs at $s_\ell\simeq3.5$, and smoothing with $\kappa=1$ lowers $C_{\ell,m}$ by a factor $\simeq0.45$, as a Gaussian convolution of Eq.~\eqref{doubleamp} predicts. In \textsf{EI}, the natural peak lies at $s_\ell\simeq8.4$, within $\sim2\times10^{-4}r_n$ of the asymptotic bubble radius; it is reached only about centres within $\sim10^{-5}r_n$ of the nucleation point, and smoothing erases it, moving the maximum to $r\sim15\,r_H(N_c)$. The overall bubble radius can thus be much larger than the Hubble radius even when the intrinsic width of the compaction peak is not. Smoothing accounts approximately for the limited spatial resolution of the separate-universe description, but does not replace a dynamical treatment of inflaton gradients across the shell.

A bubble nucleated at $N_n$ remains isolated until $N_{\rm iso}$, when the region used to evaluate its compaction has converted, if no other bubble nucleates at some $N'$ within the comoving distance $L=\sigma(N_n)+\sigma(N')-2\sigma(N_{\rm iso})$ of its centre. Excluding its already converted interior, of radius $r_{\rm int}=\sigma(N_n)-\sigma(N')$, the expected number of such nucleations is
\begin{equation}
I_{\rm iso}=\frac{4\pi}{3}\int_{N_*}^{N_{\rm iso}}dN'\,\frac{\Gamma\,a^3}{H}\Big[L^3-\Theta(N'-N_n)\,r_{\rm int}^3\Big],
\label{eq:Iiso}
\end{equation}
which already includes the probability that the nucleation site was still in the false vacuum. Weighting the comoving density of isolated seeds, $a_n^3\Gamma_n e^{-I_{\rm iso}}/H_n$, by the horizon volume at re-entry of $\tilde r_\ell$ gives
\begin{equation}
\beta_{\rm iso}=\int dN_n\,\frac{4\pi}{3}\,\frac{a_n^3\Gamma_n}{H_n}\,\eta\,\tilde r_\ell^3\,e^{-I_{\rm iso}}\,\Theta_{\rm coll},
\label{eq:betaiso}
\end{equation}
where $\Theta_{\rm coll}(N_n)$ selects supercritical profiles. Since $\Theta_{\rm coll}$, $\eta$ and $\tilde r_\ell$ depend on the response $K(N_c)$, set by $(f_{{\rm PT},*},\alpha,\alpha_2)$ and the background, but not on $\lambda_{\rm PT}$, and $I_{\rm iso}\propto\lambda_{\rm PT}$, one has $\beta_{\rm iso}\propto\lambda_{\rm PT}$ for $I_{\rm iso}\ll1$. We evaluate Eq.~\eqref{eq:betaiso} semi-analytically, smoothing each profile about the nucleation point over $\lambda=\kappa r_H[N_c(r_m)]$, with $r_m$ the peak of its unsmoothed $C$. Against Monte Carlo realizations containing a bubble nucleated at a prescribed $N_n$, with $I_{\rm iso}<10^{-2}$, collapse decisions agree over the range of $N_n$ that dominates $\beta_{\rm iso}$, $\beta_{\rm iso}$ agrees to $1\%$ for $\kappa=1$, and competing nucleations follow Eq.~\eqref{eq:Iiso}. Rescaling the nearly spherical events of the nominal realizations, which sample only the late part of the collapse window, would instead underestimate $\beta_{\rm iso}$ by a factor $\simeq8$.

For the response of \textsf{EI}, $\beta_{\rm iso}/\lambda_{\rm PT}\simeq 6.5\times10^3$ for $\kappa=1$, changing by $20\%$ for $\kappa\in[0.5,2]$ and by a factor $0.55$--$2.2$ if a boundary of the type-II region replaces $r_\ell$. The asteroid-mass benchmark keeps $\alpha$, $\alpha_2$ and $c$ of \textsf{EI} at $\Delta N_{\rm PT}=22.5$, with $f_{{\rm PT},*}=3.9\times10^{-3}$ compensating for the different $\epsilon$, so that $A(N_c)$ matches that of \textsf{EI} to within $4\%$; there $I_{\rm iso}<10^{-13}$, and realizations with a bubble at five values of $N_n$ reproduce its collapse decisions. Integrating Eq.~\eqref{eq:fPBH} over the mass spectrum, $\kappa\in[0.5,2]$, the characteristic radius and $\eta\in[0.3,1]$ place $\lambda_{\rm PT}$ for $f_{\rm PBH}=1$ between $6\times10^{-21}$ and $5\times10^{-20}$.

\textit{Nucleation and Monte Carlo realizations}---Since nucleations follow a Poisson process~\cite{Turner:1992tz,Athron:2023xlk}, the mean false-vacuum fraction is $\bar F(N)=\exp[-\bar f(N)]$, with
\begin{equation}
\bar f(N) = \frac{4\pi}{3}\int_{N_*}^{N}\frac{dN'}{H(N')}\,\Gamma(N')\,a^3(N')\,\big[\sigma(N')-\sigma(N)\big]^3.
\label{eq:Fbar}
\end{equation}
If $\bar F$ does not vanish by the end of inflation, the remaining false vacuum converts at that time on a uniform-density hypersurface, a prescription for completion rather than a dynamical calculation of the final transition.

In each realization, we place a random centre and, for each shell of radius $r$, generate explicitly the bubbles with final radius $r_b\ge s\,r$, with $s=0.1$, nucleated as a Poisson process within a ball of radius $(1/s+1)\,r_b$. Smaller bubbles enter through the mean probability of not having been covered, which is exact on average. Each shell is sampled at $2000$ points on a randomly rotated Fibonacci lattice, with 10 shells per $e$-fold; a realization contains $\sim10^3$ explicit bubbles in \textsf{EI} and \textsf{LI}, and $\sim10^4$ in \textsf{CO}. Both the radial and the three-dimensional smoothing use a Gaussian of fixed width $\lambda=\kappa\,r_H(N_c(r_m^{(0)}))$, with $r_m^{(0)}$ the peak of the unsmoothed profile about the random centre. The three-dimensional analysis is applied to every realization whose unsmoothed profile passes a type-I criterion (858, 127 and 286 in \textsf{EI}, \textsf{LI} and \textsf{CO}), about the random centre, the point of vanishing dipole and the maximum of $\zeta$. 

We call a candidate nearly spherical when, about the same centre and for all three smoothing scales $\kappa=0.5$, 1 and 2, it is of type II, passes Eq.~\eqref{eq:Escriva}, and has $\sigma_D/\langle D\rangle_\Omega<0.1$ on the peak shell. The threshold of these candidates lies within the calibrated range, $\kappa_E\lesssim300$, for $\kappa=2$ and mostly for $\kappa=1$, whereas for $\kappa=0.5$ it is extrapolated. Their number in \textsf{EI} changes little with the rate exponent: 13, 24 and 18 in $10^5$ realizations for $c=10$, 30 and 80, respectively.

\textit{Collapse criteria}---For type-I perturbations, collapse is decided at the peak $r_m$ of $C$ against the threshold~\cite{Escriva:2019phb}
\begin{equation}
\begin{split}
   \delta_c(q)=&\frac{4}{15}\,\frac{e^{-1/q}\,q^{1-5/(2q)}}{\Gamma\!\left(\frac{5}{2q}\right)-\Gamma\!\left(\frac{5}{2q},\frac{1}{q}\right)},\\
  q\equiv&-\frac{r_m^2\, C''(r_m)}{4\,C(r_m)\big[1-\frac32C(r_m)\big]},  
\end{split}
  \label{eq:EGS}
\end{equation}
where $\Gamma(a,z)$ is the upper incomplete gamma function. The factor $1-\frac32C$ arises because the shape parameter of Ref.~\cite{Escriva:2019phb} is defined with respect to the areal radius, $q=-\tilde r_m^2\,(d^2C/d\tilde r^2)/(4C)$~\cite{Musco:2020jjb}. Since $q$ depends on the amplitude, we impose $C(r_m)>\delta_c(q)$ self-consistently at the critical amplitude~\cite{Musco:2020jjb}. For type-II perturbations, $C$ saturates and its curvature no longer characterizes the profile, so we use the criterion of Ref.~\cite{Escriva:2025rja}: the maximum $C_{\ell,m}$ of $C_\ell$, at $r_\ell$, must exceed a threshold set by its curvature there, $\kappa_E\equiv-r_\ell^2C_\ell''(r_\ell)$,
\begin{equation}
  C_{\ell,c}(\kappa_E)=
  \begin{cases}
    \dfrac43\left[1-\sqrt{1-\dfrac32\,\delta_c(q)}\right], & \kappa_E\le 21.3,\\[3mm]
    0.520\,\kappa_E^{0.267}, & \kappa_E> 21.3.
  \end{cases}
  \label{eq:Escriva}
\end{equation}
In the first branch, $\delta_c$ is given by Eq.~(\ref{eq:EGS}) evaluated at the $q$ that satisfies $\kappa_E=4q\,\delta_c(q)\sqrt{1-3\delta_c(q)/2}$, which follows from Eq.~(\ref{eq:EGS}) and $C=C_\ell-\frac38C_\ell^2$ at the threshold. This criterion was calibrated for both types of perturbations, up to $\kappa_E\simeq300$; above this value we extrapolate the power law.

\textit{Masses and abundance}---Near threshold, collapse is a critical phenomenon~\cite{Choptuik:1992jv,Evans:1994pj}, and the PBH mass follows~\cite{Niemeyer:1997mt,Musco:2008hv,Musco:2012au}
\begin{equation}
  M = \mathcal{K}\,M_H\,\big[C(r_m)-C_c\big]^{\gamma_c},
  \qquad
  M_H=\frac{4\pi M_{\rm Pl}^2}{H},
  \label{eq:mass}
\end{equation}
with $\mathcal{K}\simeq3.3$, $\gamma_c\simeq0.36$, $M_H$ the horizon mass at re-entry, $aH\tilde r_m=1$, computed from the reheating history of the background, and $C_c$ the self-consistent threshold of each realization. 

Equation~\eqref{eq:mass} is calibrated near threshold for type-I configurations. Its extrapolation to strongly
supercritical type-II profiles, for which the nonlinear compaction is not monotonic in its linear counterpart, introduces additional uncertainties in both the mass scaling and the choice of characteristic radius. In radiation domination, a scale $\tilde r$ re-enters with $M_H=4\pi M_{\rm Pl}^2a_{\rm reh}^2H_{\rm reh}\tilde r^2$; with $a_{\rm reh}^2H_{\rm reh}=a_{\rm end}^2H_{\rm end} e^{(1-3w_{\rm reh})\Delta N_{\rm reh}/2}$ and the expression of $\tilde r_\ell$, this gives Eq.~\eqref{eq:Miso1}.

The fraction of the energy density that collapses into PBHs per logarithmic mass interval is estimated by summing over the supercritical configurations and normalizing by the total number of realizations $N_{\rm real}$~\cite{Carr:2020gox,Gouttenoire:2026vgf},
\begin{equation}
  \beta(M) = \frac{1}{N_{\rm real}}\sum_{i}\frac{M_i}{M_{H,i}}\,\delta_D\!\left(\ln M-\ln M_i\right),
  \label{eq:beta}
\end{equation}
and their fraction of the dark matter today is~\cite{Carr:2020gox}
\begin{equation}
  f_{\rm PBH}(M)\simeq 2.4\left(\frac{g_*}{106.75}\right)^{-1/4}\left(\frac{M_{\rm eq}}{M_H}\right)^{1/2}\beta(M),
  \label{eq:fPBH}
\end{equation}
with $M_{\rm eq}\simeq2.8\times10^{17}M_\odot$ the horizon mass at matter-radiation equality and $g_*$ the relativistic degrees of freedom at formation. PBHs lighter than $\sim5\times10^{14}$\,g have evaporated by today.

For \textsf{T1}--\textsf{T3}, the extrapolated $f_{\rm PBH}$ is $1.4\times10^{-28}$, $4.1\times10^{-6}$ and $4.2\times10^{-4}$; $1.8\times10^{-23}$, $6.4\times10^{-13}$ and $0.77$; and $1.4\times10^{-15}$, $6.4\times10^{-32}$ and $4.0\times10^{-23}$ for $\kappa=0.5$, 1 and 2, respectively. Changing the fitted fraction of the tail from $0.5\%$ to $2\%$ shifts these abundances by 6--10 decades, while imposing a
fixed tail exponent can induce variations of several tens of decades.

\endgroup

\end{document}